\documentclass[12pt,a4paper,oneside]{article}
\usepackage[utf8]{inputenc}
\usepackage{times}
\usepackage[none]{hyphenat}
\usepackage{setspace}
\usepackage[protrusion=false,letterspace=75]{microtype}
\usepackage{ragged2e}
\usepackage{amsmath}
\usepackage{amsfonts}
\usepackage{amssymb}
\usepackage{makeidx}
\usepackage{graphicx}
\usepackage[left=2.5cm,right=2.5cm,top=2.5cm,bottom=2.5cm]{geometry}
\usepackage{cite}
\usepackage{url}
\usepackage{hyperref}

\usepackage{array}
\newcolumntype{C}[1]{>{\centering\let\newline\\\arraybackslash\hspace{2pt}}m{#1}}

\usepackage{tabularx}

\def \newsection{\vspace{12pt}\textbf}

\def \newpar{\vspace{6pt}}
\def \newref{\vspace{6pt}}
\def \figtab{\small}

\newcommand{\YEAR}{0}
\newcommand{\VOLUME}{0}
\newcommand{\NUMBER}{0}
\newcommand{\DOI}{10.2478/arsa-0000-0000}
\usepackage{fancyhdr}
\begin{document}
\sloppy
\thispagestyle{fancy}

\vspace*{38pt}

% ===============================================================================================
% start of the AUTHOR section
% ===============================================================================================

\begin{center}{\large\bf\uppercase{
A Modern Approach to Studying Solar Plasmas:\\
Integrating CMOS Detectors with Bragg Crystal Spectrometers}}
\end{center}

\vspace*{4pt}

\begin{center}
\textls{
Żaneta \uppercase{Szaforz}$^1$, Mirosław \MakeUppercase{Kowaliński}$^1$, Jarosław {\fontencoding{T1}\selectfont B\k{A}KA\L A}$^1$, Marek {\fontencoding{T1}\selectfont ST\k{E}\'{S}LICKI}$^1$,  Daniel \MakeUppercase{Ścisłowski}$^1$, Janusz \uppercase{Sylwester}$^1$, Piotr \uppercase{Podgórski}$^1$, Grzegorz \MakeUppercase{Gazdowicz}$^2$, Marcin \MakeUppercase{Brzyski}$^2$, Marcel \MakeUppercase{Piszak}$^2$ \\

\vspace{6pt}

$^1$Space Research Centre, Polish Academy of Sciences, ul. Bartycka 18a, 00-716 Warszawa, Poland\\
$^2$SOLARIS National Synchrotron Radiation Centre, ul. Czerwone Maki 98, 30-392 Kraków, Poland\\

\vspace{6pt}

e-mails: zs@cbk.pan.wroc.pl, mk@cbk.pan.wroc.pl, jb@cbk.pan.wroc.pl, sm@cbk.pan.wroc.pl, ds@cbk.pan.wroc.pl, js@cbk.pan.wroc.pl, pp@cbk.pan.wroc.pl, grzegorz.gazdowicz@uj.edu.pl, marcin.brzyski@uj.edu.pl, marcel.piszak@uj.edu.pl\\
}
\end{center}

\vspace{30pt}

{\bf ABSTRACT.} Bragg crystal spectrometers have played a crucial role in the study of solar X-ray emissions, providing insights into highly ionized elements in solar flares. This paper presents the development and testing of the BRAXIS (BRAgg Crystal X-ray Instrument for Spectroscopy) prototype, an advanced X-ray spectrometer designed for observing selected lines of highly ionized elements in a wide range of soft X-ray radiation (1.5-25 Å).

As part of the instrument development, the performance of a CMOS detector used in the prototype was investigated. In particular, the angular response of the detector, event morphology, and spectral performance were studied under laboratory X-ray illumination in order to evaluate its suitability for Bragg spectroscopy and its capability to distinguish higher-order reflections.

Tests were conducted at the SOLARIS synchrotron to assess the performance of the instrument, with results highlighting key areas for optimization, including crystal alignment procedures and detector calibration. The insights gained from these experiments pave the way for further refinement of BRAXIS and its potential deployment in future space-based solar observation missions.

\newpar {\bf Keywords:} Sun, Bragg Spectrometer, Prototype.

% article content

\newsection {1. INTRODUCTION}

\newpar Although we have known that the solar corona is hot -- millions of Kelvin -- since the discovery of the coronal Fe XIV emission in 1939, exactly how plasma is heated in solar flares and active regions remains poorly understood even today. Elemental abundances of key ions in the corona provide unique diagnostics of how plasma is heated and transported in the solar atmosphere.

\newpar An important early stage in the development of high-resolution solar X-ray spectroscopy was provided by the Soviet-led Intercosmos program. The Intercosmos-4 satellite, launched in 1970, carried X-ray instrumentation including a solar X-ray spectroheliograph and an X-ray photometer, providing some of the early space-borne observations of solar X-ray spectra (Grineva et al., 1973). High-resolution X-ray spectroscopy was subsequently performed with the Intercosmos-7 mission, which enabled measurements of spectral features such as the Mg XII line at 8.42~\AA\ in solar active regions (Jakimiec et al., 1975). A particularly important step was achieved with Intercosmos-16, launched in 1976, which carried a flat-crystal ADP Bragg spectrometer for high-resolution observations of solar active-region plasmas. Approximately 60 spectra were recorded, including observations in the 9.14--9.33~\AA\ range containing prominent Mg XI resonance, intercombination, forbidden, and satellite lines (Krutov et al., 1981). These early observations demonstrated the diagnostic potential of high-resolution X-ray spectroscopy for studying hot solar plasmas and established an important foundation for subsequent space-borne Bragg spectrometers.

\newpar The Intercosmos program was also of particular importance for the development of Polish space research and solar X-ray instrumentation. The Wrocław solar physics group developed the first Polish space-borne scientific instrument, an X-ray spectroheliograph, which was launched aboard the Vertikal-1 sounding rocket on 28 November 1970 as part of the Intercosmos program. The experiment marked an important milestone in Polish solar X-ray research and established a long-standing involvement of the Wrocław group in the development and analysis of space-borne X-ray instrumentation. Researchers from the group subsequently participated in the analysis of high-resolution solar X-ray spectra obtained during the Intercosmos missions.

\newpar The development of Bragg crystal spectroscopy continued with the Solar Maximum Mission (SMM) satellite, launched in 1980. SMM carried both the Flat Crystal Spectrometer (FCS) and the Bent Crystal Spectrometer (BCS), providing high-resolution observations of solar X-ray emission (Acton et al., 1980). The SMM BCS covered several narrow spectral ranges containing emission from highly ionized iron and calcium, including the Fe XXV and Fe XXVI complexes and the Ca XIX lines. These observations provided detailed diagnostics of the temperature, density, and dynamics of hot flare plasma. The BCS employed one-dimensional position-sensitive proportional counters, in which the wavelength of a diffracted photon was determined from its position along the detector. Thus, the detector was an integral part of the spectrometer geometry, providing the spatial information required for wavelength reconstruction.

\newpar The Yohkoh spacecraft, launched in 1991, carried an improved Bent Crystal Spectrometer (BCS) together with other X-ray instruments (Culhane et al., 1991). The Yohkoh BCS retained the concept of position-sensitive gas proportional counters and used four bent crystals to observe narrow spectral bands containing the resonance lines and associated satellite lines of Fe XXVI near 1.78~\AA, Fe XXV near 1.85~\AA, Ca XIX near 3.18~\AA, and S XV near 5.04~\AA. These spectral features provided sensitive diagnostics of high-temperature plasma during solar flares, refining our understanding of flare dynamics and coronal heating mechanisms. Yohkoh's BCS data revealed new insights into the temporal evolution of high-temperature plasma and the role of magnetic reconnection in flare initiation. However, as in earlier instruments, the spectral information was encoded primarily through the spatial distribution of photons recorded by position-sensitive gas proportional counters rather than through direct measurement of the photon energy.

\newpar A further development was provided by the RESIK instrument aboard the CORONAS-F satellite (Sylwester et al., 2005). RESIK was a four-channel bent-crystal spectrometer that measured solar X-ray spectra in the 3.3--6.1~\AA\ range. Its spectral coverage included numerous emission lines of highly ionized elements, particularly Si, S, Ar, and K, and provided an extensive database of soft X-ray spectra from solar flares. The instrument employed position-sensitive proportional counters derived from the detector technology developed for the Yohkoh BCS. Silicon and quartz crystals were used in the four channels, reducing the fluorescence background compared with the high-Z germanium crystals used in the Yohkoh BCS. In addition, pulse-height analysis allowed solar photons to be separated, at least partially, from the crystal-fluorescence background. RESIK, therefore, combined high spectral resolution with improved background control and demonstrated the scientific value of compact bent-crystal spectrometers for investigating solar plasma composition and thermodynamic conditions.

\newpar Another important contribution from the Wrocław solar physics group was the DIOGENESS spectrometer (Sylwester and F\'{a}rn\'{i}k, 1990). DIOGENESS employed four scanning flat crystals covering the spectral regions around the He-like Si XIII, S XV, and Ca XIX line complexes, at approximately 6.65~\AA, 5.04~\AA, and 3.18~\AA, respectively. Two crystals observing the Ca XIX region were arranged in a Dopplerometer configuration, allowing spatial and spectral displacements of the observed emission to be separated. During its short operational period in 2001, DIOGENESS obtained 140 high-resolution spectra from eight solar flares, including flares ranging from GOES class C9 to X5. These observations demonstrated the capability of scanning crystal spectrometers to provide detailed information on plasma motions and flare energy release and complemented the measurements obtained by the RESIK bent-crystal spectrometer on the same spacecraft. The experience gained through the development and operation of RESIK and DIOGENESS provided an important foundation for subsequent Polish developments in solar X-ray spectroscopy.

\newpar Building on these achievements, our team aims to develop a next-generation X-ray spectrometer capable of enhancing our understanding of solar plasma dynamics. Its design draws from the lessons learned in previous missions while incorporating modern detector technologies aimed at improving spectral resolution, dynamic range, and measurement stability. Instead of relying exclusively on the spatial response of a position-sensitive gas proportional counter, BRAXIS employs an energy-resolving CMOS detector, allowing the energy deposited by individual X-ray photons to be measured simultaneously with their position on the detector. This additional energy information provides a means of discriminating between first- and higher-order Bragg reflections while retaining the spatial information required for wavelength reconstruction. The combination of a bent Bragg crystal with a spatially resolving, energy-sensitive CMOS detector is, therefore, intended to overcome some of the limitations of earlier spectrometers and provide a compact and versatile architecture for future solar X-ray observations.

\newsection {2. CMOS DETECTOR}

\newpar The detector subsystem is a critical component of any Bragg crystal spectrometer, as it directly determines the achievable sensitivity, dynamic range, and accuracy of spectral measurements. In the BRAXIS instrument, where precise reconstruction of the diffraction patterns is required, detector characteristics such as quantum efficiency, noise performance, and response uniformity play a central role. CMOS sensors are increasingly used for solar X-ray observations because they combine high frame rates with low noise and robust radiation tolerance. These features enable detailed imaging of rapid, dynamic events such as flares (Ogino et al., 2021). Their fast readout and on-chip processing allow continuous high-cadence monitoring that captures rapid intensity changes and fine temporal structure in X-ray bursts, while backside illumination and thicker depletion regions improve quantum efficiency at soft X-ray energies. These characteristics make CMOS detectors well-suited for studying solar flares and transient solar events.
Beyond imaging, CMOS technologies enable compact, multifunctional instruments -- particularly well suited for crystal spectrometers. Functions such as event-triggered readout, region-of-interest selection, and on-board compression reduce telemetry demands and allow efficient operation during periods of high photon flux. Low power consumption, reduced mass, and simplified focal-plane assembly are especially beneficial for instruments such as BRAXIS, designed with future space deployment in mind. The combination of high dynamic range, rapid cadence, and system-level flexibility positions CMOS as a key detector technology for next-generation solar X-ray missions focused on flare dynamics, particle acceleration, and coronal heating.

%\newpar The prototype of the BRAXIS instrument utilizes a GSENSE400BSI detector. The sensor is a backside-illuminated CMOS designed for X-ray photometry and spectroscopy. Its peak quantum efficiency of $95\%$ at 570~nm (Harada et al., 2019) and $>50\%$ detection efficiency over 0.4-4 keV (Ogino et al., 2024) ensures that a large fraction of incoming photons are converted into measurable signals, which is vital for maximizing sensitivity in low-flux X-ray environments, such as Bragg spectrometers (Ma et al., 2015).

\newpar The prototype of the BRAXIS instrument utilizes a GSENSE400BSI detector, a backside-illuminated CMOS sensor suitable for low-noise photon detection. Its applicability to soft X-ray photon-counting measurements has been experimentally demonstrated by Narukage et al. (2020), who evaluated the GSENSE400-BSI sensor using an $^{55}Fe$ X-ray source and demonstrated its capability for photon-counting measurements in the soft X-ray range. This makes the detector suitable for the detection of the low-intensity X-ray signals expected in the BRAXIS spectrometer. The 11~$\mu$m pixel size and 2048$\times$2048 pixel matrix provide sufficient spatial sampling of spectral line profiles while maintaining a large active area for photon collection. In Bragg spectroscopy, adequate spatial sampling is required to resolve and characterize the profiles of spectral lines, while a large collecting area is advantageous because of the relatively low efficiency of Bragg diffraction. These properties make the detector well suited for both imaging and spectral analysis. Its energy resolution is 192 eV at 5.9 keV (Wang et al., 2018).

\newpar Low readout noise (1.6 e$^{-}$) and low dark current of the GSENSE400BSI detector, even at room temperature, are essential in spectroscopic applications. Moreover, the sensor supports readout at up to 48~fps, enabling single-count spectroscopy of relatively intense X-ray fluxes of strong solar flares (Ogino et al., 2024). Its low power consumption ($<650$~mW) and compact packaging make it ideal for integration into space-based or laboratory X-ray instruments, where thermal and power budgets are constrained (Ogino et al., 2024). The combination of high quantum efficiency, low noise, wide dynamic range, and fast readout makes it a suitable detector for precise and sensitive X-ray photometry and spectroscopy (Ogino et al., 2021). A Chinese-led time-domain X-ray mission focused on soft X-ray all-sky surveys, leveraging GSENSE400BSI as the baseline for Wide-field X-ray Telescope (WXT) focal plane detectors (Wang et al., 2018).

\newpar In Bragg crystal spectrometers, the detector is illuminated over a range of incidence angles determined by the diffraction geometry. Consequently, maintaining a stable detector response across different illumination angles is essential. Bragg spectroscopy relies on a precise correlation between diffraction angle and photon energy; therefore, any angle-dependent variation in detector sensitivity, charge sharing, or point-spread function may introduce systematic errors in peak positions, intensities, and line shapes. Uniform angular response preserves the true relative intensities of spectral lines, ensures that rocking-curve widths reflect crystal properties rather than detector artifacts, and prevents systematic errors in energy calibration when combining data from multiple detector regions or successive exposures.

\begin{center}
  \includegraphics[height=8.0cm]{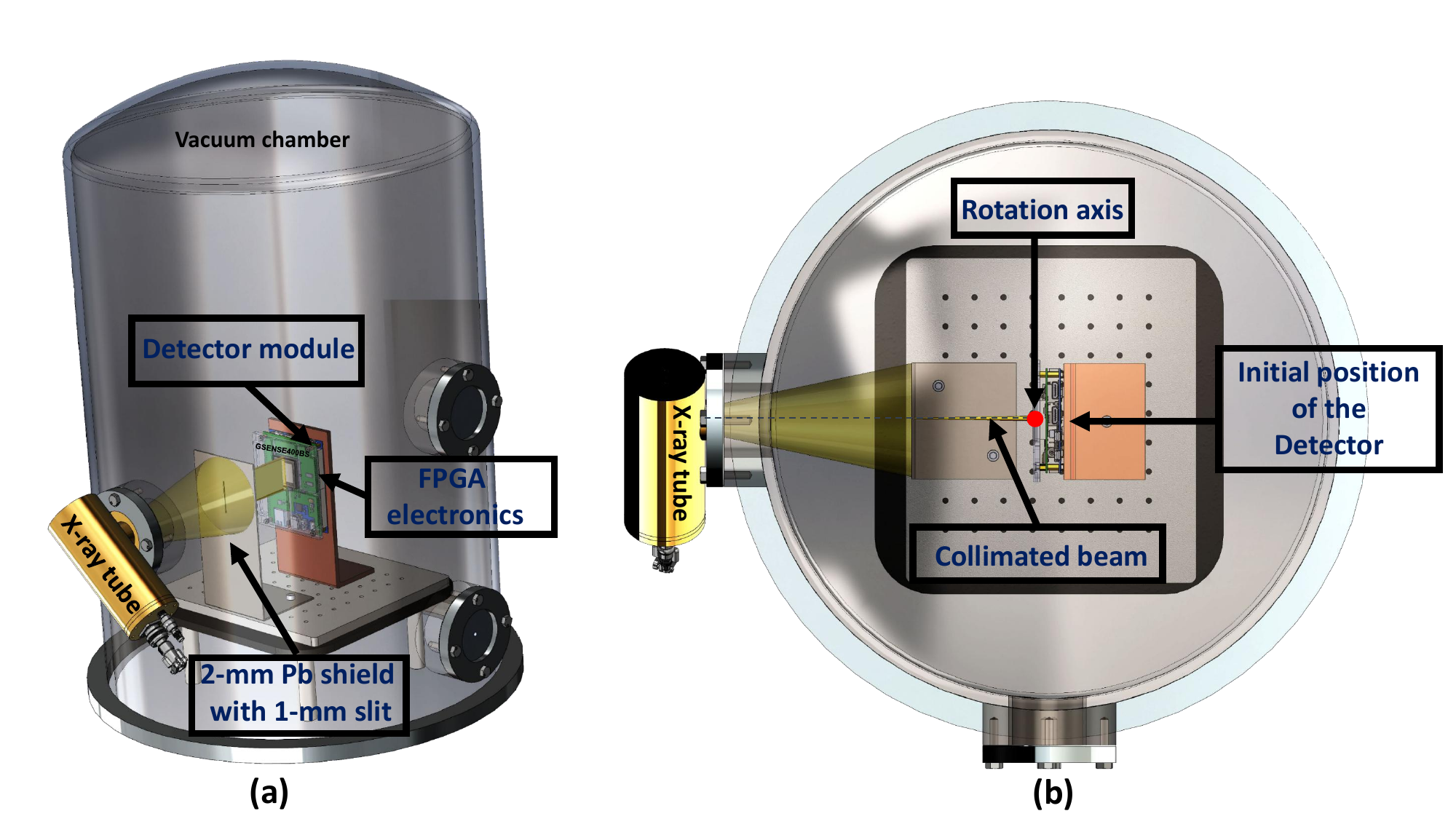}
\vspace{6pt}	\\
\figtab {\bf Figure 1.} Schematic view of the measurement setup used for the detector angular-response measurements, shown from two perspectives: side view (a) and top view (b). The X-ray tube and the slit remained fixed, while the CMOS detector module and its FPGA-based readout electronics were rotated about the vertical axis (red dot).
\end{center}

\newpar Therefore, to study the detector angular-response uniformity, the CMOS was illuminated by an X-ray lamp at different angles, ranging from perpendicular ($90^\circ$) to very shallow angles ($< 20^\circ$).The GSENSE400BSI sensor was mounted in a vacuum chamber maintained at 0.1 Torr. The detector was illuminated using an Oxford Instruments Jupiter 5000 Series X-ray tube operated at 50 kV and 50 W. According to the manufacturer, the tube has an unobstructed cone of illumination of $23^\circ$ [Oxford Instruments Jupiter 5000 Series datasheet]. The distance between the source focal spot and the detector surface was approximately 30 cm. The measurement geometry is shown schematically in Figure 1.

\newpar The measurements were performed using a slit-collimation geometry. The primary X-ray beam, with an unobstructed cone angle of $23^\circ$, was directed onto a 2.0-mm-thick lead shield positioned 200 mm from the source focal spot. A 1.0-mm-wide slit machined in the shield transmitted only a narrow portion of the primary beam. The X-ray tube aperture is 11.43\,mm; therefore, the slit restricts the angular spread of the beam to approximately $3^\circ$. The detector plane was positioned 100 mm behind the rear surface of the shield.
%{Assuming a point-like source, the slit defined a full angular spread of approximately $0.28^\circ$ and produced an approximately 1.5-mm-wide illuminated strip on the detector.}
The X-ray tube remained fixed during the measurements, while the detector module, together with its FPGA-based readout electronics, was rotated about the vertical axis indicated in Fig.~1. The measurements were performed using the CMOS detector operating in energy-dispersive mode alone, without the Bragg crystal.

\newpar For the analysis, a single-pixel event was defined as an event for which the charge generated by the photon is collected within one pixel only. A multi-pixel event is an event for which the generated charge is distributed over two or more adjacent pixels, resulting in detectable signals in multiple pixels. For each detector orientation, the fractions of single-pixel and multi-pixel events were calculated relative to the total number of recorded events.

\begin{center}
  \includegraphics[height=8.0cm]{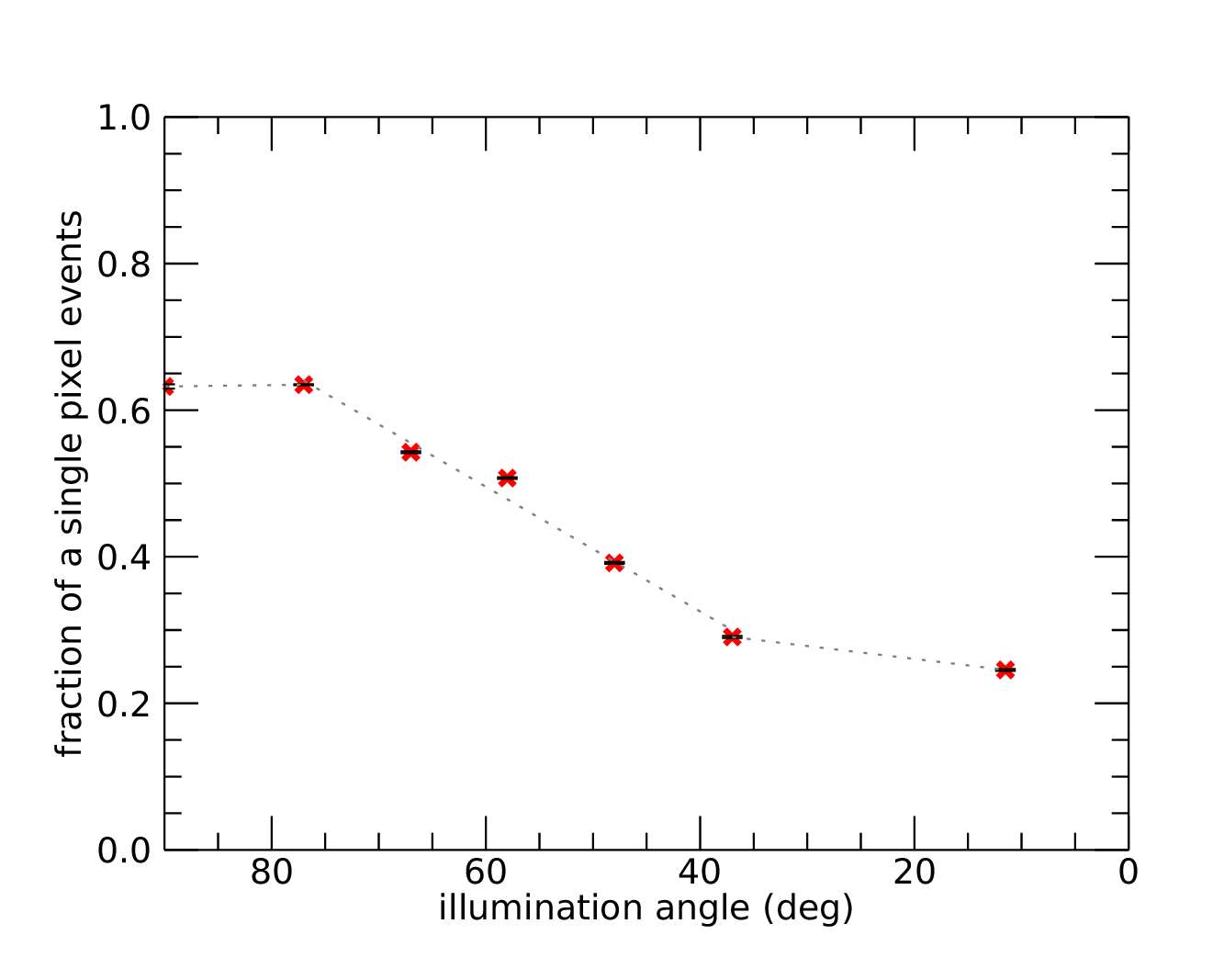}
\vspace{6pt}	\\
\figtab {\bf Figure 2.} A fraction of a single pixel events as a function of illumination angle. The $90^\circ$ angle corresponds to perpendicular illumination of the detector.
\end{center}

\newpar Among about $0.5$~million photons registered by the detector, $63.4\pm0.5\%$ were single pixel events at near perpendicular angles of illumination ($90^\circ\pm13^\circ$). At lower illumination angles, which are rarely encountered in conventional Bragg spectrometers, the fraction of single pixel events drops linearly to $29.1\pm0.2\%$ at $37^\circ$ illumination angle (Figure 2). This linear relationship is broken for lower angles ($<\sim30^\circ$). The histograms of track lengths left by single and multi-pixel events are presented in Fig.~3. The number of multi-pixel tracks start to slightly increase for a shallower angles ($<55^\circ$). The directionality of multi-pixel tracks (3 and more pixels) is presented in Fig.~4.

\begin{center}
  \includegraphics[height=8.0cm]{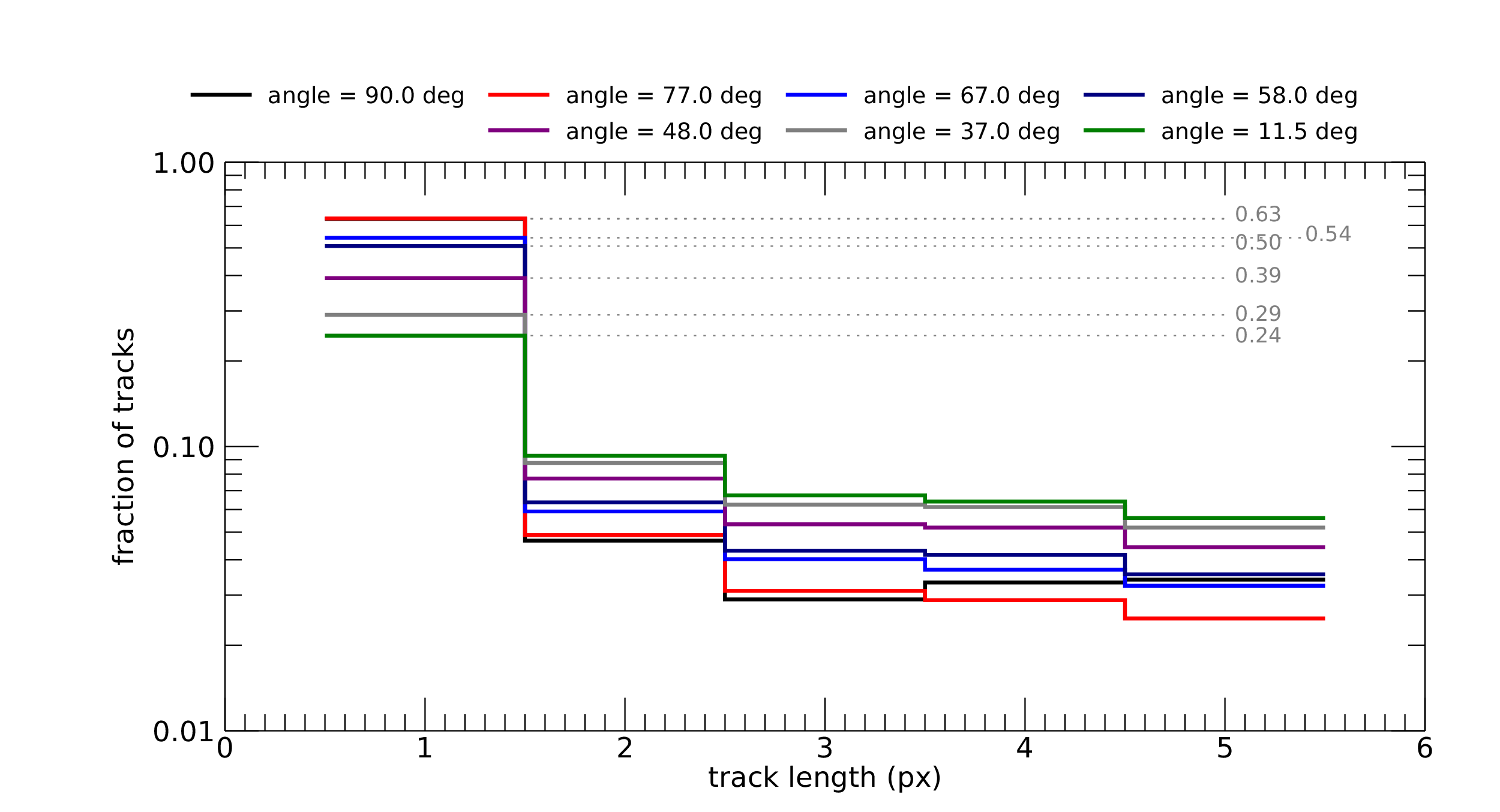}
\vspace{6pt}	\\
\figtab {\bf Figure 3.} Distribution of pixel track lengths.
\end{center}

The track direction is defined as the angle between the principal axis of the connected pixel cluster and the vertical axis of the pixel matrix (column direction). Thus, tracks aligned with the pixel columns correspond to $0^\circ$ (``vertical''), while tracks aligned with the pixel rows correspond to $90^\circ$ (``horizontal'').
The preferred direction is vertical ($0^\circ$). What is worth noting is that there are almost no horizontal tracks ($\pm90^\circ$), as well as no visible asymmetry of the histogram presented, suggesting a high preference for the vertical direction of the track.

\begin{center}
  \includegraphics[height=8.0cm]{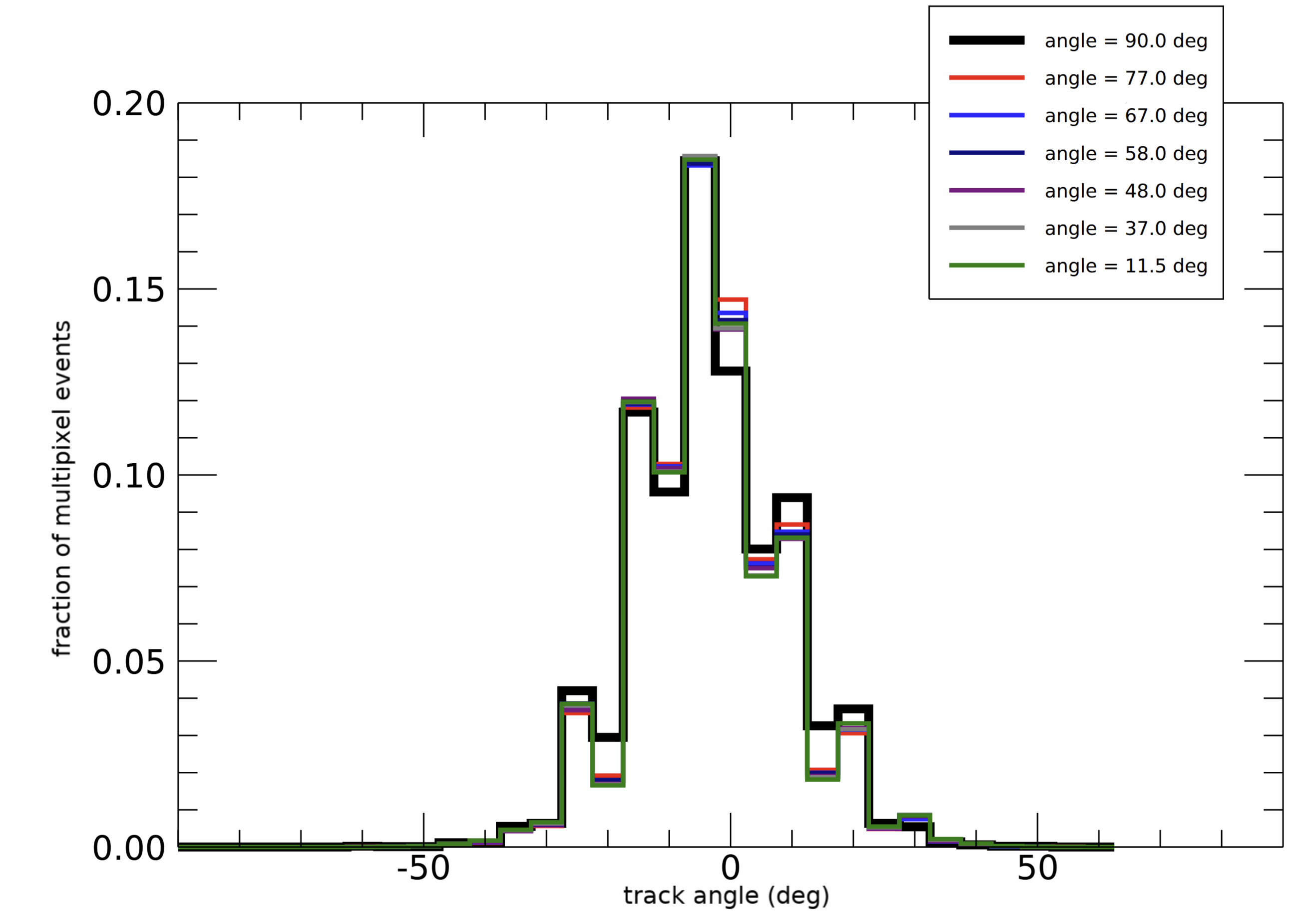}
\vspace{6pt}	\\
\figtab {\bf Figure 4.} Distribution of multi-pixel tracks directionality for tracks longer than 2 pixels. Colors of the histograms indicate different illumination angles.
\end{center}

%\newpar This matching response reduces the need for complex angle-dependent calibration curves, simplifies background subtraction and normalization, and improves detection sensitivity for weak features by keeping signal-to-noise behavior consistent across the detector, thus ensuring uniformity of the detector response.
\newpar For the application considered here, the most relevant result is the detector response at illumination angles close to normal incidence. Such incidence angles are characteristic of Bragg crystal spectrometers, where X-rays are directed approximately perpendicular to the detector surface. In the case of the planned BRAXIS instrument, the expected deviation from normal incidence is approximately $\pm5^\circ$. The measurements at near-normal incidence show a high degree of consistency in the detector response. Therefore, within the angular range relevant to the intended application, no complex angle-dependent correction is expected to be required. This can simplify the detector calibration and subsequent processing of the spectroscopic data, including normalization and background treatment.

\newpar The BRAXIS instrument consists of crystal spectrometers in which photon detection is intrinsically coupled with the Bragg diffraction process. Diffraction occurs according to the Bragg law, $ n\lambda = 2d\sin\theta $, where $n$ is the diffraction order (1, 2, or 3), $\lambda$ is the wavelength of incident radiation, $d$ is the crystal lattice spacing, and $\theta$ is the angle of incidence. Higher-order Bragg reflections arise when the path difference between waves scattered from successive lattice planes equals an integer multiple of the wavelength. In practice, a single set of lattice planes produces a series of harmonics at angles satisfying the relation, and these harmonics manifest as additional peaks whose angular positions scale with $n$. The integrated intensity of higher orders typically decreases with increasing $n$ due to the combined effects of the atomic form factor, absorption, and the structure factor, while the intrinsic rocking curve width and dynamical diffraction effects modify peak shapes and can broaden or asymmetrically distort higher order features (Sylwester et al., 2005). In spectroscopic applications, these harmonics produce contaminating wavelengths that bias measured spectra and cause spectral overlap.

\begin{center}
  \includegraphics[height=8.0cm]{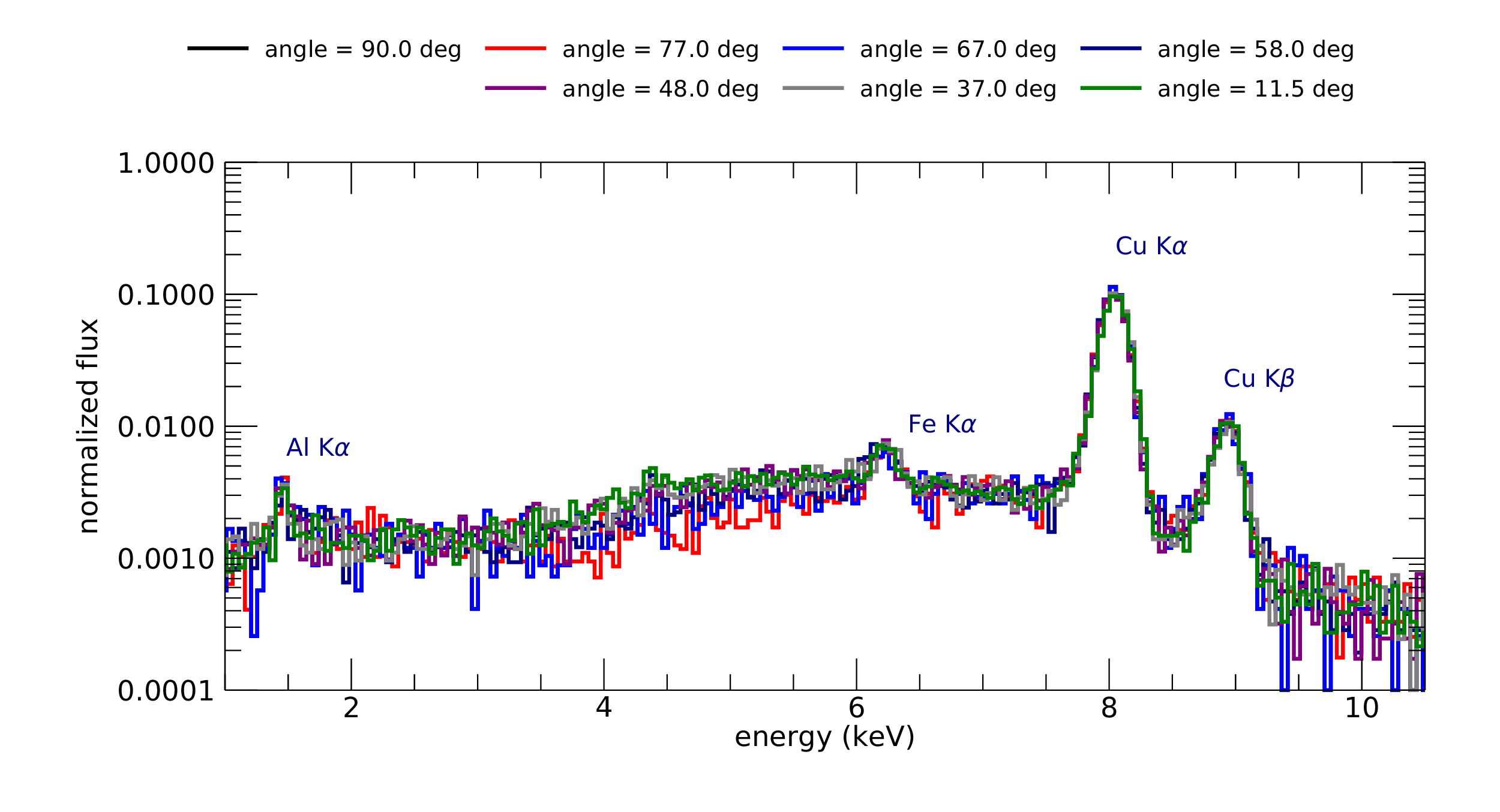}
\vspace{6pt}	\\
\figtab {\bf Figure 5.} Measured normalized X-ray spectrum of the X-ray lamp. Colors of the histograms indicate different illumination angles. For each incidence angle, the spectrum was normalized by dividing the measured flux by the corresponding total flux.
\end{center}

\newpar Therefore, distinguishing between different orders of X-ray Bragg reflections is essential to achieve accurate spectral diagnostics on a Bragg spectrometer, especially when using energy-resolving detectors such as the GSENSE400BSI CMOS sensors. Energy-resolving detectors help discriminate these orders by measuring the photon energy directly, enabling the separation of true first-order spectral lines from unwanted higher order contributions. This prevents misinterpretation of plasma composition, temperature, or ionization states and ultimately improves the reliability and fidelity of high-resolution X-ray spectroscopy in astrophysical applications (Siarkowski et al., 2016). Figure 5 presents spectra measured by the GSENSE400BSI sensor of the Oxford Instruments X-ray tube (50\,kV, 1\,mA, 50\,W). The spectra are composed based on energy deposited in a sensor for a single pixel event. The lamp is equipped with a copper anode; therefore, the most prominent lines are K$\alpha$ and K$\beta$ Cu lines. Additionally, parts of the assembly contained aluminum and iron, and therefore, Al K$\alpha$ and Fe K$\alpha$ lines are also visible in the spectra. The measured spectral resolution of the detector is $\sim0.22$\,keV (FWHM) at 8\,keV and does not depend on the incidence angle. This allows easy distinction between Bragg reflection orders.

\newpar Above results are directly relevant for the BRAXIS optical configuration. In the bent-crystal geometry, diffracted photons reach different regions of the detector under slightly varying incidence angles. The observed stability of the spectral response, combined with predictable charge-sharing behavior, indicates that detector-induced distortions of rocking curves and line profiles remain limited. This simplifies calibration procedures and supports reliable reconstruction of high-resolution Bragg spectra.

\newsection {3. EXPERIMENTAL SETUP}

%\begin{center}
 % \includegraphics[height=7.0cm]{konstrukcja.png}
  %\includegraphics[height=7.0cm]{Braxis_setup.png}
%\vspace{6pt}	\\
%\figtab {\bf Figure 1.} LEFT: BRAXIS prototape mechanical construction. RIGHT: Experimental setup.
%\end{center}

\begin{center}
  \includegraphics[height=9.0cm]{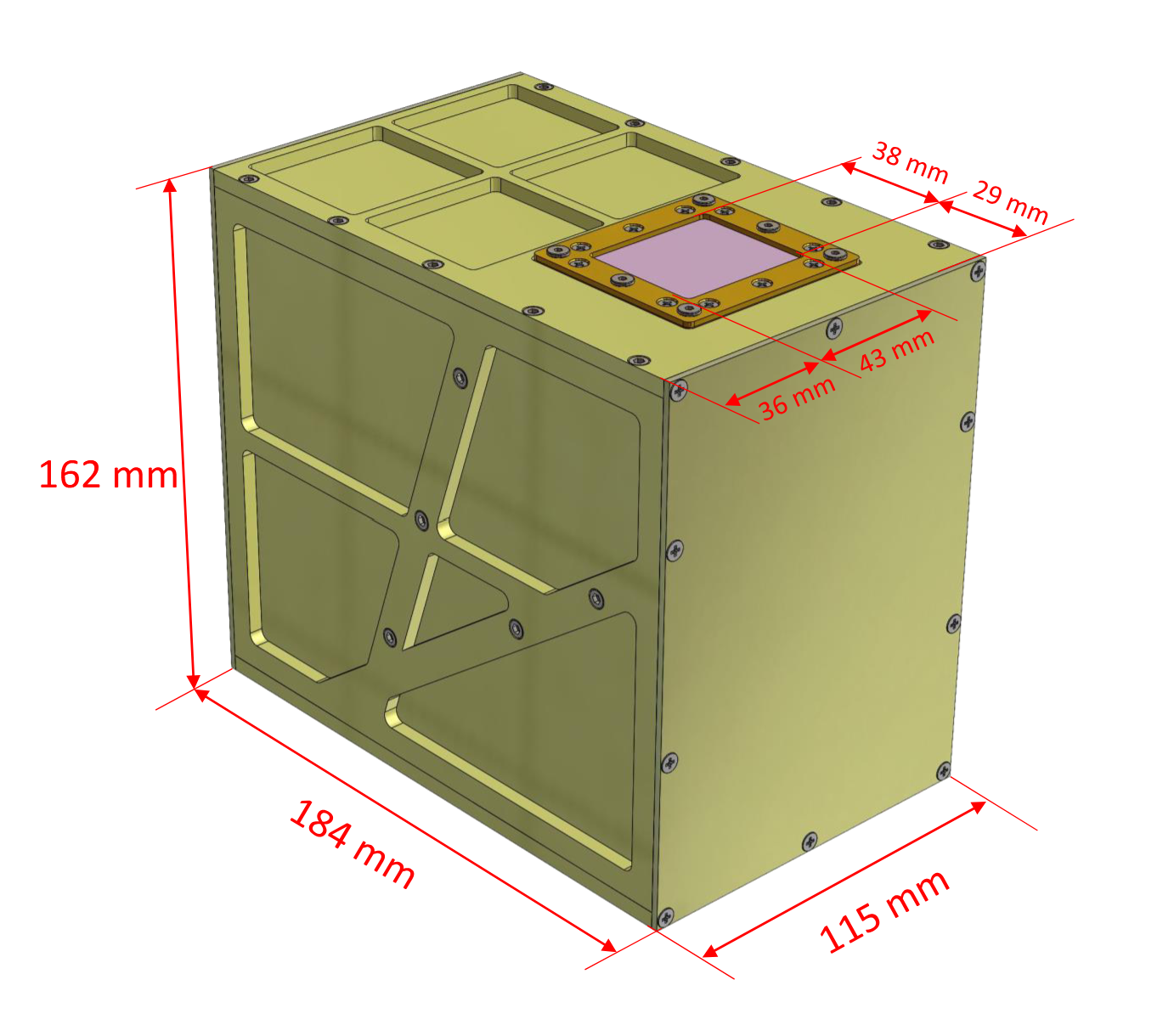}
\vspace{6pt}	\\
\figtab {\bf Figure 6.} Mechanical construction of the BRAXIS prototype spectrometer module.
\end{center}

\newpar The entire BRAXIS design consists of six pairs of spectrometer modules, each optimized to observe a specific band within the soft X-ray range (1.5–25 Å). For prototype testing, we selected the single module dedicated to the observation of highly ionized sulfur lines. The dimensions of this module are 184 × 115 × 162 mm, with a total weight of approximately 2 kg. The mechanical structure of the prototype is shown in Figure 6.

\newpar The optical system includes a cylindrically bent silicon (Si 111) crystal with a nominal curvature radius of 0.700 m, precisely bent to optimize the Bragg reflection of X-rays in the desired wavelength range. The diffracted X-rays in BRAXIS are intended to be recorded by GSENSE4040BSI-BBM-NPN-AR2 CMOS detectors. However, due to limited availability during development, a smaller version, GSENSE400BSI detector, was employed in the prototype. The two detectors differ primarily in pixel size and full-well capacity: the GSENSE4040BSI-BBM-NPN-AR2 has a 9-$\mu$m pixel size and a full-well capacity of approximately 39~ke$^-$, whereas the GSENSE400BSI has an 11-$\mu$m pixel size and a full-well capacity of approximately 91~ke$^-$. The smaller pixel size may affect charge sharing between neighboring pixels, while the different full-well capacity may influence the detector response at relatively high charge deposition levels and the onset of saturation. These differences should, therefore, be considered when transferring absolute quantitative detector-response characteristics from the prototype to the intended detector. However, they do not alter the underlying X-ray detection and charge-generation mechanisms relevant to the laboratory validation presented here. The GSENSE400BSI was, therefore, considered suitable for the qualitative interpretation of the investigated Bragg diffraction effects. The detector was integrated with a dedicated FPGA-based MIMAS A7 control unit for data acquisition and synchronization.

\newpar To minimize background radiation, a Kapton filter coated with a 1000-Å aluminum layer was installed at the beam entrance. This filter transmission is illustrated in Figure~7.

\begin{center}
  \includegraphics[height=8.0cm]{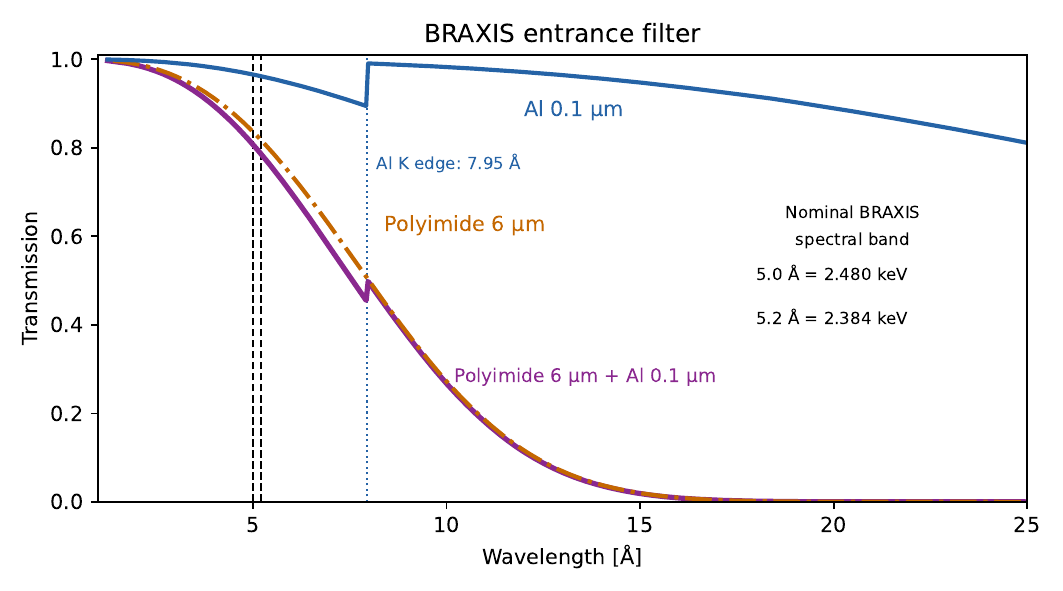}
\vspace{6pt}	\\
\figtab {\bf Figure 7.}
 Calculated normal-incidence X-ray transmission of the BRAXIS entrance filter. The filter consists of a 6-µm polyimide foil coated with a 0.1-µm aluminum layer. The red dashed curve represents the transmission of the polyimide foil, the blue curve represents the aluminum layer, and the solid violet curve represents the combined transmission of both layers. The calculations assumed densities of 1.43 g cm$^{-3}$ for polyimide and 2.70 g cm$^{-3}$ for aluminum. The two black dashed vertical lines indicate the nominal spectral range of the tested BRAXIS sulfur module, 5.0–5.2 Å, corresponding to 2.480–2.384 keV. The Al K absorption edge is visible at approximately 7.95 Å. The transmission data were calculated using the CXRO Filter Transmission calculator and the optical constants compiled by Henke et al. (1993).
\end{center}

\newpar The experimental campaign was carried out at the ASTRA beamline of the SOLARIS National Synchrotron Radiation Centre in Krakow. The BRAXIS prototype was mounted in a vacuum chamber maintained at 20 Torr. The distance between the chamber entrance and the BRAXIS crystal was approximately 20 cm. At the photon energies used in the experiment, the transmission through the residual gas over this distance was not expected to introduce a significant modification of the monochromatized beam spectrum. A custom-designed support system enabled precise positioning of the instrument along two perpendicular axes relative to the synchrotron beam, allowing accurate alignment of the crystal with the incoming radiation. The positioning system and the installation of the BRAXIS prototype inside the vacuum chamber are shown in Figure~8(a) and (b), respectively. The synchrotron radiation was monochromatized at the ASTRA beamline, providing a well-defined photon energy for the measurements. The photon energy was set by the beamline monochromator and was known for each measurement.

\begin{center}
  \includegraphics[height=11.0cm]{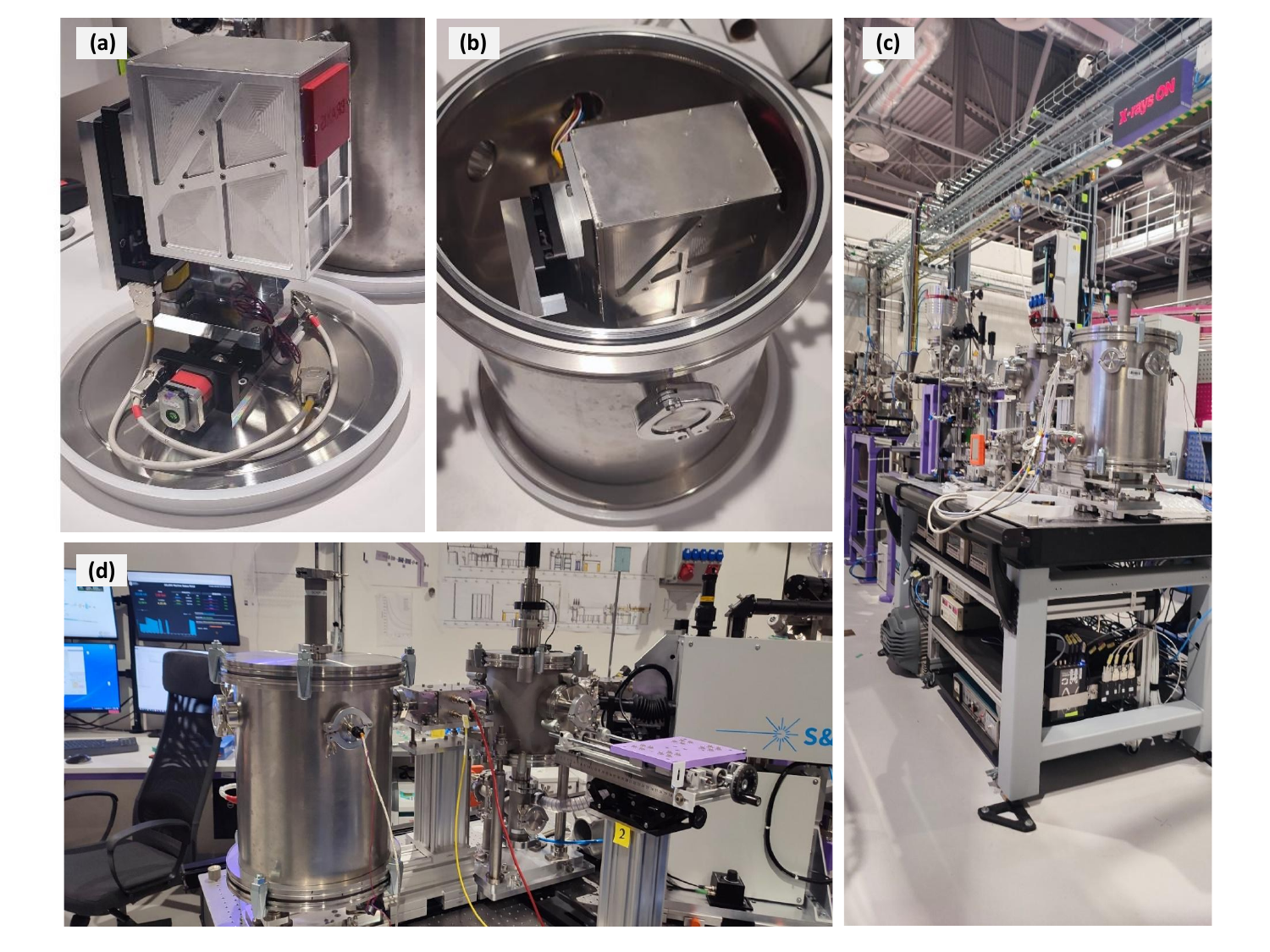}
\vspace{6pt}	\\
\figtab {\bf Figure 8.} Photographic documentation of the BRAXIS prototype installation and testing at the ASTRA beamline of the SOLARIS National Synchrotron Radiation Centre. (a) Close-up view of the BRAXIS prototype mounted on the support system used for precise positioning of the instrument along two perpendicular axes relative to the synchrotron beam. (b) BRAXIS installed inside the vacuum chamber. (c) and (d) Overall views of the ASTRA experimental end station showing the BRAXIS setup connected to the beamline.
\end{center}

\begin{center}
  \includegraphics[height=8.0cm]{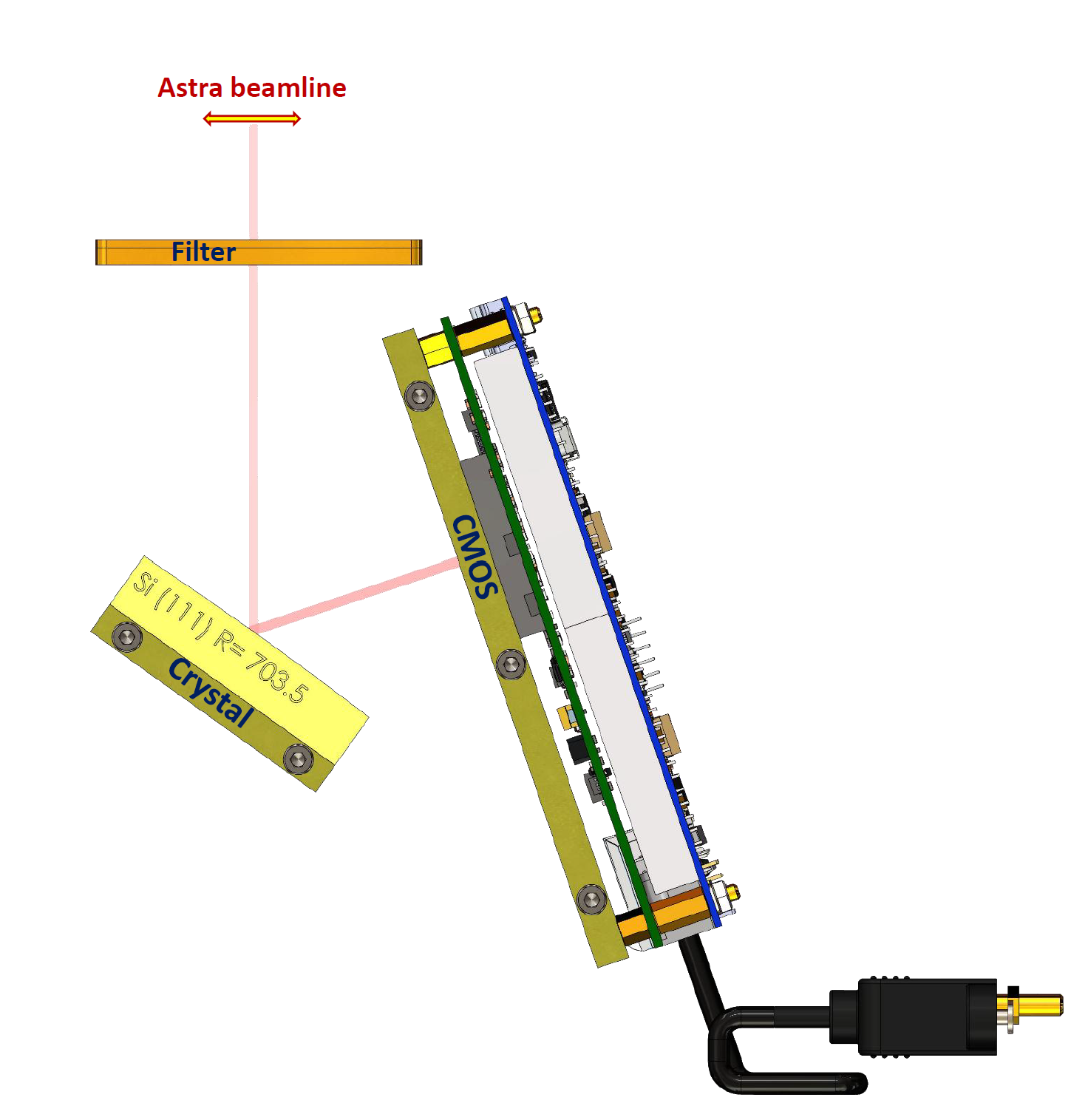}
\vspace{6pt}	\\
\figtab {\bf Figure 9.} Schematic representation of the internal configuration of the BRAXIS prototype. The collimated synchrotron beam (red) passes through the entrance filter (orange) and is diffracted by the bent crystal (yellow) toward the detector. The detector is integrated with a dedicated FPGA-based MIMAS A7 control unit.
\end{center}

\newpar As shown in Figure~9, the collimated synchrotron beam passed through the entrance filter, was diffracted by the bent crystal via Bragg reflection, and finally reached the detector. Due to the bent-crystal geometry, the diffracted photons illuminate the detector over a finite range of incidence angles, making detector angular-response uniformity an important factor in measurement accuracy. The testing procedure included alignment of the spectrometer module, fine-tuning of the guidance system, optimization of exposure times, and measurement of beam intensity using aluminum filters of varying thicknesses. The overall arrangement of the ASTRA experimental end station and the connection of the BRAXIS setup to the beamline are shown in Figure~8(c) and (d). Figure~8 provides photographic documentation of the actual BRAXIS installation and the experimental environment in which the measurements were performed.

\newsection {4. RESULTS}

\newpar Initial tests revealed challenges in detecting Bragg reflections, with successful observations occurring only after narrowing the initial energy range from 2300–2500 eV to 2300–2375 eV and refining positional adjustments along the crystal dispersion. Since the photon energy of the monochromatized synchrotron beam was known independently from the position of the detected Bragg reflection, the measured reflection positions could be directly compared with the theoretical Bragg positions. A key finding was the observed energy shift in Bragg reflections (2320--2361 eV) compared to theoretical predictions (2407--2455 eV), attributed primarily to a misalignment between the crystal optical axis and the crystal lattice planes, as well as possible misalignments within the instrument.
%A key finding was the observed energy shift in Bragg reflections (2320–2361 eV) compared to theoretical predictions (2407-2455 eV), attributed primarily to crystal optical vs crystal lattice planes misalignment, as well as possible misalignments inside the instrument.
Detector-related effects, such as charge sharing and energy reconstruction uncertainties, were evaluated but are not expected to produce shifts of the observed magnitude.

\newpar Additionally, unexpected beam profiles were recorded due to a detector sensor electronic read-out problem, necessitating correction strategies. Instead of the anticipated bright streak, recorded images showed beam fragments displaced over a 265-pixel range. The observed beam fragmentation was additionally influenced by detector response non-uniformities caused by localized sensor damage. This highlights the sensitivity of Bragg spectroscopy to detector integrity and emphasizes the importance of stable pixel response and charge-collection efficiency. Corrective measures improved alignment, resulting in improved data acquisition. Figure~10 illustrates an example of the corrected beam image recorded by the detector together with the corresponding intensity profile used to estimate the spatial resolution of the system. The flat-topped central part of the recorded profile results from saturation of the CMOS detector. These saturated data points were excluded from the Gaussian fitting procedure, and the fit was performed only using the unsaturated portions of the rising and falling sides of the Bragg reflection. The additional artifacts visible along the recorded spectral line were subsequently identified as being caused by localized damage to the CMOS sensor.
%Figure~9 illustrates an example of the corrected beam image recorded by the detector together with the corresponding intensity profile used to estimate the spatial resolution of the system.

\begin{center}
  \includegraphics[height=5.7cm]{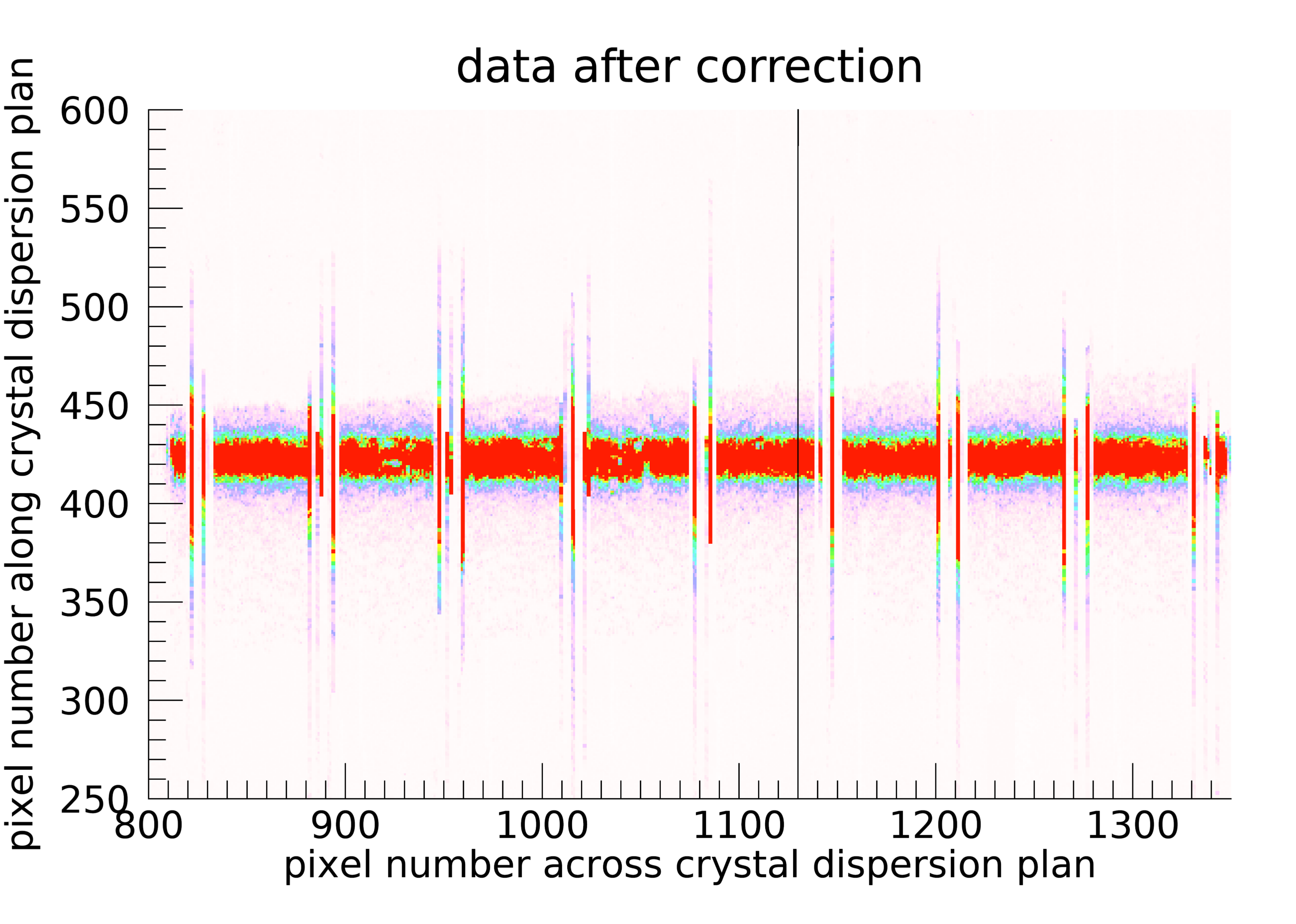}
  \includegraphics[height=5.7cm]{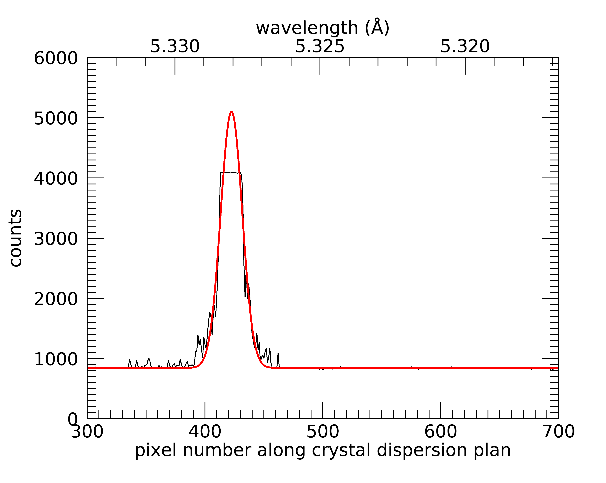}
\vspace{6pt}	\\
\figtab {\bf Figure 10.} LEFT: Image of the Bragg-reflected beam recorded by the detector after alignment and correction procedures. Residual artifacts are caused by localized damage to the CMOS sensor. RIGHT: Intensity profile extracted along the black vertical line in the left panel. The measured profile (black) is saturated in its central part. The saturated data points were excluded from the Gaussian fit (red), which was performed using only the unsaturated portions of the profile. The measured FWHM of the fitted profile is 24.1 pixels, corresponding to 0.0009~\AA.
%\figtab {\bf Figure 9.} LEFT: Image of the beam on the detector after corrections. While some unwanted effects have been reduced, the data still requires further processing. RIGHT: A data profile extracted along the black vertical line in the left plot. The measured data (black, saturated in the central part) are overlaid with a Gaussian fit (red). The FWHM of this profile is 24.1 pixels, which corresponds to 0.0009 Å.
\end{center}

\begin{center}
  \includegraphics[height=6.0cm]{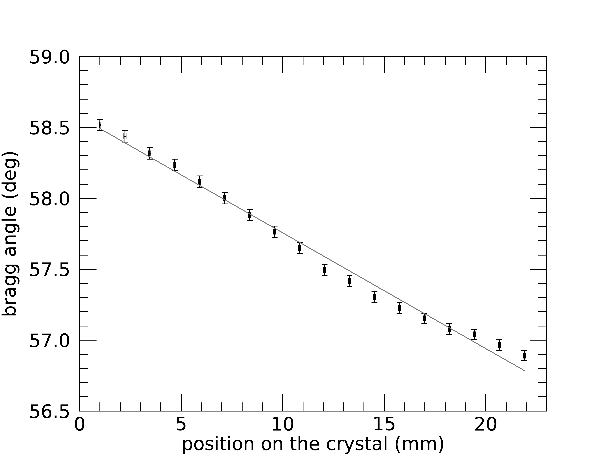}
\vspace{6pt}	\\
\figtab {\bf Figure 11.} Analysis of the crystal curvature. Measurement of the reflection point on the crystal relative to the angle of reflection from the crystal. The gray line presents an average determined radius of cylindrical curvature (702 mm). This indicates a small deviation from the desired, constant curvature of 700 mm.
\end{center}

\newpar Despite these challenges, the experiment yielded valuable data. The analysis of the reflection position as a function of diffraction angle, presented in Figure~11, allowed a direct determination of the crystal curvature and its deviation from the desired constant value. As shown in Figure~10, the crystal's curvature radius was accurately determined to be 702 mm, closely aligning with the design parameters. The spatial profile of the diffracted beam (Figure~10, right panel) enabled an estimation of the system resolution. The measured FWHM of 24.1 pixels characterizes the width of the reflected beam projected onto the detector. Using the known dispersion relation of the spectrometer geometry, this spatial width corresponds to a wavelength resolution of 0.0009 Å, consistent with the expected performance of the prototype configuration. The achieved resolution reflects the combined effects of crystal rocking-curve width, system geometry, and detector performance. In particular, the low readout noise and stable energy response of the CMOS sensor ensured that detector-induced broadening remained negligible compared to \textbf{crystal} contributions. The spectral resolution of the instrument was assessed, providing insights into its performance and potential areas for future optimization.

\newsection {5. CONCLUSIONS}

\newpar The BRAXIS prototype demonstrated promising performance, although discrepancies in energy shifts and beam profiles highlighted areas for improvement. Enhancements in alignment procedures and real-time correction systems are recommended to improve future measurement accuracy.

\newpar The observed energy shift underscores the need for improved crystal alignment techniques and potential refinements in crystal wafer manufacturing to reduce structural variations. Moreover, the detection of fragmented beam profiles suggests a requirement for more robust detectors, possibly incorporating redundancy to mitigate encountered sensor damage.
\newpar The dedicated detector characterization studies performed during the campaign provided additional insight into the behavior of the CMOS sensor under conditions relevant for Bragg spectroscopy. The measurements of angular response and event morphology confirmed that detector-related effects remain predictable and do not introduce significant systematic distortions within the operational regions of the sensor. These results indicate that the detector performance was sufficient for prototype validation and that the dominant limitations of the system were associated primarily with alignment and opto-mechanical factors.

\newpar Comparing these results with previous spectrometers, BRAXIS shows great potential for higher sensitivity and resolution, provided the identified challenges are addressed. Lessons learned from this experiment will inform future development stages, ensuring greater reliability and precision in solar observations.

\newpar The BRAXIS prototype represents a significant step forward in the development of advanced Bragg crystal spectrometers for solar observations. The insights gained from these initial tests provide a roadmap for future instrument optimization, ensuring greater accuracy in X-ray spectral measurements. These findings will support ongoing efforts to refine BRAXIS and pave the way for its integration into future solar space missions.

\vspace{12pt}

{\bf Acknowledgments.} This research was funded by the National Science Centre, Poland, grant No. 2025/57/B/ST9/01445. The synchrotron test was carried out under the SOLARIS Project ID: 233037. The authors thank the SOLARIS synchrotron facility staff for their invaluable support during the experimental campaign.

\newsection {REFERENCES}

\newref Acton, L. W., et al. (1980) The Solar Maximum Mission. Solar Physics, 65(1), 53-76.

%\newref Ma, C., et al. A 4MP high-dynamic-range, low-noise CMOS image sensor. SPIE Conference Series, 2015.

\newref Culhane, J. L., et al. (1991) The Yohkoh Mission for Solar X-ray Astronomy. Solar Physics, 136(1), 1-16.

\newref Grineva, Y. I., et al. (1973). Solar X-Ray Spectra Observed from the ‘Intercosmos-4’ Satellite and the ‘Vertical-2’ Rocket. Solar Physics, 29, 441–446.

\newref Henke, J. L., et al. (1993) X-Ray Interactions: Photoabsorption, Scattering, Transmission, and Reflection at E = 50-30,000 eV, Z = 1-92. Atomic Data and Nuclear Data Tables, Volume 54, Issue 2, p. 181-342.

\newref Jakimiec, J., et al. (1975). Analysis of the intensities and profiles of the spectral line Mg XII 8.42 Å in the solar X-ray spectrum. Solar Physics, 44, 391–401

\newref Krutov, V. V., et al., (1981). Analysis of the high-resolution X-ray spectra obtained aboard the Intercosmos 16 satellite. I. Identification of the lines in the 9.14–9.33 Å spectral region. Solar Physics, 73, 105–119.

\newref Narukagea, N., et al. (2020) High-speed back-illuminated CMOS sensor for photon-counting-type imaging-spectroscopy in the soft X-ray range. Nuclear Instruments and Methods in Physics Research Section A: Accelerators, Spectrometers, Detectors and Associated Equipment, Volume 950, Article 162974

\newref Ogino, N., et al. Performance verification of next-generation Si CMOS soft X-ray detector for space applications. NIM-A, 2021

\newref Ogino, N., et al. High-speed readout system of X-ray CMOS image sensor for time domain astronomy. JInst, 2024

\newref Siarkowski, M., et al. (2016) Experimental Astronomy, vol. 41, no. 3, p.327-350.

\newref Sylwester, J., et al. (2005) RESIK: A Bent Crystal Spectrometer for Studies of Solar Coronal Plasma Composition. Solar Physics, 226(1), 45-72.

\newref Sylwester, J., F\'{a}rn\'{i}k, F. (1990) Astronomical Institutes of Czechoslovakia, Bulletin (ISSN 0004-6248), vol. 41, no. 3, May 1990, p. 149-157.

%\newref Harada, T., et al. Energy- and spatial-resolved detection using a backside-illuminated CMOS  sensor in the soft X-ray region. Applied Physics Express, 2019.

\newref Wang, W., et al. Developments of scientific CMOS as focal plane detector for Einstein Probe mission. SPIE Conference Series, 2018.

\end{document}